\documentclass[twocolumn]{openjournal}

\usepackage{graphicx}
\usepackage{amsmath}
\usepackage{txfonts}
\usepackage{booktabs}
\usepackage[colorlinks=true,allcolors=blue]{hyperref}

\graphicspath{{./}}

\newcommand{\lodestar}{\textsc{lodestar}}
\newcommand{\indicate}{\textsc{indicate}}
\newcommand{\Lam}{\Lambda}
\newcommand{\sigd}{\sigma_{d}}

\newcommand{\CSBoth}{$\sigma$~Cen, $\nu$~Cen, $\phi$~Lup and Antares}
\newcommand{\CSMocks}{100}

\newcommand{\CSNewFour}{$\beta$~Sco}
\newcommand{\CSNotSig}{$\delta$~Sco, $\sigma$~Sco, Acrux, CrA-North and Chamaeleon-1}

\newcommand{\CSSmoothHi}{70}
\newcommand{\CSSmoothLo}{31}
\newcommand{\CSTested}{10}

\newcommand{\CarBlockPc}{2}

\newcommand{\CarFisherP}{3.5\times10^{-7}}
\newcommand{\CarIndAME}{+3.5}
\newcommand{\CarIndAMEHi}{+8.0}
\newcommand{\CarIndAMELo}{-0.1}
\newcommand{\CarIndMatchedHi}{+5.2}
\newcommand{\CarIndMatchedLo}{0.0}

\newcommand{\CarNonOB}{33.7}

\newcommand{\CarOB}{56.0}

\newcommand{\CarOdds}{2.50}

\newcommand{\CmpIndCarMatched}{+2.0}
\newcommand{\CmpIndCarRaw}{+38.7}

\newcommand{\CmpMaxMatched}{+2.0}

\newcommand{\DRModelPlxGain}{1.34}
\newcommand{\DRModelPmGain}{2.37}
\newcommand{\DROriAgree}{91.3}
\newcommand{\DROriBiasMed}{-65.4}

\newcommand{\DROriDetFour}{2061}

\newcommand{\DROriDetThree}{1988}
\newcommand{\DROriDplx}{-40.4}
\newcommand{\DROriLamCIFour}{0.90}
\newcommand{\DROriLamCIThree}{0.98}

\newcommand{\DROriLambdaIntFour}{4.1}
\newcommand{\DROriLambdaIntThree}{2.0}

\newcommand{\DROriLosExFour}{+0.031}
\newcommand{\DROriLosExThree}{+0.033}

\newcommand{\DROriMoved}{17}
\newcommand{\DROriN}{4870}
\newcommand{\DROriNGroups}{6}

\newcommand{\DROriONCHiThree}{9.0}

\newcommand{\DROriONCIntFour}{10.1}
\newcommand{\DROriONCIntThree}{7.6}
\newcommand{\DROriONCIntZp}{9.6}

\newcommand{\DROriONCLoThree}{6.5}
\newcommand{\DROriONCObsFour}{11.3}
\newcommand{\DROriONCObsThree}{10.2}
\newcommand{\DROriONCSdRmsFour}{5.0}
\newcommand{\DROriONCSdRmsThree}{6.7}

\newcommand{\DROriPlxGain}{1.42}
\newcommand{\DROriPmGain}{2.23}
\newcommand{\DROriResFour}{5}
\newcommand{\DROriResThree}{2}

\newcommand{\DROriSdFour}{4.39}
\newcommand{\DROriSdThree}{6.02}

\newcommand{\DROriSigmaHiThree}{1.5}

\newcommand{\DROriSigmaIntFour}{4.4}

\newcommand{\DROriTwentyFiveIntFour}{7.9}
\newcommand{\DROriTwentyFiveIntThree}{6.0}

\newcommand{\DROriUnstableFour}{81}
\newcommand{\DROriUnstableThree}{115}
\newcommand{\DRScoAgree}{94.5}
\newcommand{\DRScoDetFour}{4912}

\newcommand{\DRScoDetThree}{4916}

\newcommand{\DRScoLamCIFour}{0.33}
\newcommand{\DRScoLamCIThree}{0.45}

\newcommand{\DRScoLosExFour}{-0.034}
\newcommand{\DRScoLosExThree}{-0.034}

\newcommand{\DRScoMovedPct}{1.6}
\newcommand{\DRScoN}{9111}
\newcommand{\DRScoNGroups}{33}
\newcommand{\DRScoNewlyResolved}{CrA-Main, $\mu$~Sco and Chamaeleon-2}

\newcommand{\DRScoPlxGain}{1.63}
\newcommand{\DRScoResFour}{33}
\newcommand{\DRScoResThree}{30}
\newcommand{\DRScoSdFour}{0.47}
\newcommand{\DRScoSdThree}{0.78}
\newcommand{\DRScoSigmaCenFour}{14.6}
\newcommand{\DRScoSigmaCenThree}{14.5}

\newcommand{\DRScoUnstableFour}{61}
\newcommand{\DRScoUnstableThree}{120}

\newcommand{\HoFieldsThree}{18}
\newcommand{\HoFieldsTwo}{48}
\newcommand{\HoHdbTThree}{67.5}

\newcommand{\HoIndThree}{67.2}

\newcommand{\HoIndTwo}{76.6}

\newcommand{\HoLodThree}{71.5}

\newcommand{\HoLodTwo}{77.1}

\newcommand{\NClaims}{86}

\newcommand{\NcBoxPlainOne}{2.7}

\newcommand{\NcBoxWinOne}{0.9}

\newcommand{\NcEdgeFields}{460}
\newcommand{\NcEdgePlainAny}{33}
\newcommand{\NcEdgeWinAny}{2}
\newcommand{\NcFpFields}{10}
\newcommand{\NcFpPlainAny}{8}

\newcommand{\NcPredMax}{1.25}

\newcommand{\NcTailHi}{1.33}
\newcommand{\NcTailLo}{0.61}
\newcommand{\NullFields}{69}

\newcommand{\NullFieldsAnyOld}{3}

\newcommand{\OriDet}{40.1}

\newcommand{\OriGroupsRes}{2}

\newcommand{\OriLosEx}{+0.038}
\newcommand{\OriLosHi}{+0.083}
\newcommand{\OriLosLo}{-0.024}

\newcommand{\OriNGroups}{5}

\newcommand{\OriONCHi}{8.6}
\newcommand{\OriONCInt}{7.6}
\newcommand{\OriONCLo}{6.5}

\newcommand{\OriONCSd}{6.7}

\newcommand{\OriOnlyThree}{925}

\newcommand{\OriOnlyTwo}{326}

\newcommand{\OriTwentyFiveInt}{5.8}

\newcommand{\ScoDet}{51.9}

\newcommand{\ScoGroupsDepth}{36}

\newcommand{\ScoGroupsOver}{18}
\newcommand{\ScoGroupsRes}{31}

\newcommand{\ScoLosEx}{-0.029}
\newcommand{\ScoLosHi}{+0.004}
\newcommand{\ScoLosLo}{-0.058}

\newcommand{\ScoNGroups}{37}
\newcommand{\ScoNSplit}{8}

\newcommand{\ScoOnlyThree}{2299}

\newcommand{\ScoOnlyTwo}{912}

\newcommand{\ScoRateScorpioBody}{0.5}

\newcommand{\ScoSigmaCenInt}{14.7}

\newcommand{\SysField}{10}
\newcommand{\SysGlobal}{15}
\newcommand{\SysMag}{10}

\begin{document}

\title{A local-contrast statistic for stellar clustering in two and three
       dimensions: \lodestar\ applied to Sco-Cen, Orion and the Carina Nebula
       with \textit{Gaia} DR3 and DR4}

\author{J. Salgado}
\affiliation{SKA Observatory, Jodrell Bank, Lower Withington, Macclesfield,
             SK11 9FT, United Kingdom}
\email{jesusjuansalgado@gmail.com}

\begin{abstract}
Per-object clustering indices compare each star with a global reference
whose density depends on an area drawn around the data, and so cannot tell a
local overdensity from a large-scale density gradient. We develop a statistic
with a local reference and ask what the third dimension contributes at
\textit{Gaia} DR3 precision and what changes with DR4. \lodestar\ tests
whether each object is denser than its own $k_{\rm bg}$ nearest neighbours on
a ladder of scales, with a $p$-value from the Gamma law of nearest-neighbour
volumes and false-discovery-rate control. We calibrate it on simulated nulls,
validate it on held-out fields, apply it to Sco-Cen and Orion in 3D and to
the Carina Nebula in projection, and repeat the 3D analysis on \textit{Gaia}
DR4 for identical stars. The procedure is calibrated to within a factor
\NcTailLo--\NcTailHi\ down to $p = 10^{-4}$; a border correction removes the
false discoveries that survey edges cause in 3D. On held-out fields
\lodestar\ matches \indicate\ in 2D and leads in 3D. Depth adds
\ScoOnlyThree{} detections in Sco-Cen and \OriOnlyThree{} in Orion. At DR4,
on identical stars, \DRScoResFour{} of \DRScoNGroups{} Sco-Cen groups are
resolved in depth against \DRScoResThree{} at DR3, with no DR3 depth revised
beyond its interval, and the core splits of \CSBoth{} fail a
single-component null in both releases. In Orion \DROriResFour{} of
\DROriNGroups{} groups are resolved against \DROriResThree, but the ONC and
25~Ori/OB1a come out deeper than their DR3 intervals allow. In Carina, a
published NW/SE clustering difference of $\CmpIndCarRaw$ points is
$\CarIndAME$ [$\CarIndAMELo$, $\CarIndAMEHi$] at matched local surface
density. A global reference measures density relative to the field mean, not
local overdensity. Sco-Cen has resolved three-dimensional structure,
confirmed and extended at DR4; Orion's absolute depths are limited by the
calibration of the parallax errors rather than their size.
\end{abstract}


\maketitle

\section{Introduction}
\label{sec:intro}

Per-object clustering indices give every star in a catalogue a number that
measures how strongly it is associated with its neighbours. The most widely
used, \indicate\ \citep{buckner2019}, compares each star with a uniform
control lattice spanning the field, whose density follows from the sample size
and an area the user draws around the data. Two consequences follow. The index
responds to local surface density divided by the field mean, so in a field
with an internal gradient it rises on the dense side with no change in how
stars are associated; and enlarging the drawn area with the data untouched
changes every value. \citet{blaylock2022} found the first on synthetic regions.
What has not been established is how much of a published result it accounts
for, nor what should replace the global reference.

We build the reference from each object's own neighbourhood, so that
large-scale gradients enter object and reference alike. This matters most in
three dimensions, where depth comes from a parallax whose error grows as
$d^2$: a statistic cannot be trusted in 3D unless one can ask whether the
structure it finds along the line of sight is real or is the error bar. We
therefore treat depth as something to test, in Sco-Cen and Orion, two regions
that differ by a factor six in distance precision, and repeat the test on
\textit{Gaia} DR4, released on 2 December 2026.

Section~\ref{sec:statistic} defines the statistic, Sect.~\ref{sec:calib}
calibrates and validates it, Sect.~\ref{sec:3d} applies it to Sco-Cen and
Orion at DR3, Sect.~\ref{sec:carina} to Carina in projection, and
Sect.~\ref{sec:dr4} repeats the 3D analysis on DR4. A longer version with the
configuration study, a comparison with six other methods and further tests
accompanies the code (see Data availability).

\section{The \lodestar\ statistic}
\label{sec:statistic}

\lodestar\ identifies objects whose local density, at a scale set by the
neighbour order $k$, is significantly higher than that of a reference
population formed by the object's $k_{\rm bg}$ nearest neighbours. ``Detected''
means only that: a significant local overdensity, not membership, origin or
boundedness.

\paragraph{Construction.} For object $j$ in $D$ dimensions, let $r_k(j)$ be the
distance to its $k$-th nearest neighbour and $r_{\mathrm{ref},j}(k)$ the
$q_{\mathrm{ref}}$ quantile of $r_k$ over its $k_{\rm bg}$ nearest neighbours.
With $M_k$ the $q_{\mathrm{ref}}$ quantile of $\mathrm{Gamma}(k,1)$,
\begin{equation}
\begin{aligned}
u_j(k) &= M_k \left( \frac{r_k(j)}{r_{\mathrm{ref},j}(k)} \right)^{D},\qquad
\Lam_j(k) = \log_2 \frac{k}{u_j(k)},\\
p_j(k) &= P\!\left[\mathrm{Gamma}(k,1) \le u_j(k)\right].
\end{aligned}
\label{eq:lambda}
\end{equation}
Under a Poisson process of known intensity $\lambda$ the scaled volume
$\lambda V_D r_k^D$ is exactly $\mathrm{Gamma}(k,1)$ distributed, so $p$ is an
exact one-sided $p$-value conditionally on the reference being right.
Unconditionally the scatter of the reference inflates the tail, by
$\exp(k^2\sigma_\epsilon^2/2)$ if it were independent of the object; it is
small because the reference is a quantile over $k_{\rm bg}$ objects, and it is
positively correlated with the object's own fluctuation, which pushes in the
conservative direction. Section~\ref{sec:calib} measures the net effect.
$\Lam = 0$ means ``as dense as the local background'', $\Lam = 3$ eight times
denser.

\paragraph{Scales and multiplicity.} We evaluate $k \in \{4, 8, 16, 32\}$,
combine the scales per object with a Bonferroni correction,
$p_j = \min[1, 4 \min_k p_j(k)]$, and apply the Benjamini--Hochberg procedure
\citep{benjamini1995} across objects at a false discovery rate $q = 0.01$.
Running BH separately at each scale, the rule of earlier versions, does not
correct for the four looks per object and returned false discoveries in
\NullFieldsAnyOld{} of \NullFields{} Poisson fields, against none for this
rule. The ladder top and $q_{\mathrm{ref}} = 0.75$ were chosen on calibration
fields; Sect.~\ref{sec:calib} tests them on fields that played no part in the
choice.

\paragraph{Astrometric resampling.} Parallaxes are redrawn from their errors
(30 draws), the statistic is re-run on each, and the \emph{stability} of a
detection is the fraction of draws in which it survives.

\paragraph{The reference scale.} $k_{\rm bg}$ defines the population an object
is compared with. It should be about two to three times the combined
membership of the structures expected to share a neighbourhood, or a
structure raises its own reference, and otherwise as small as possible. We
use 4000 for Sco-Cen (richest group 1805), 2500 for Orion and 800 for Carina,
and check every result from half to twice that value.

\paragraph{Survey edges.} A neighbour near the boundary of the surveyed volume
has a truncated ball and too large an $r_k$, so objects just inside the
boundary look overdense. When the survey window is known we apply the border
method of spatial statistics \citep{baddeley2015}: the reference is built only
from neighbours whose own $k$-NN ball lies inside the window.

\section{Calibration and validation}
\label{sec:calib}
\label{sec:nullcal}

\paragraph{Null calibration.} On periodic Poisson fields, where there are no
edges, the realised tail probability $P(p\le\alpha)/\alpha$ lies between
\NcTailLo\ and \NcTailHi\ for every scale, configuration and $\alpha$ from
$10^{-2}$ to $10^{-4}$, although independence would predict up to
\NcPredMax\ times nominal: the positive correlation dominates. On bounded
boxes the complete procedure returns some discovery in \NcBoxPlainOne\% of
fields at $q = 0.01$, about twice nominal, because of the survey edge; holes
and irregular footprints raise this further, up to \NcFpPlainAny\ of
\NcFpFields\ fields for a fragmented 3D footprint. With the border correction
the rate on boxes is \NcBoxWinOne\% at $q = 0.01$, and of the \NcEdgeFields\
null fields containing an edge, hole, footprint or cone, \NcEdgeWinAny\ return
any discovery, against \NcEdgePlainAny\ without it. Two nulls are not edges
and remain the user's to handle: a density gradient steep enough to vary by a
large factor across one reference neighbourhood, and a sharp density step,
whose dense side \emph{is} a local overdensity.

\begin{figure*}
\centering
\includegraphics[width=\textwidth]{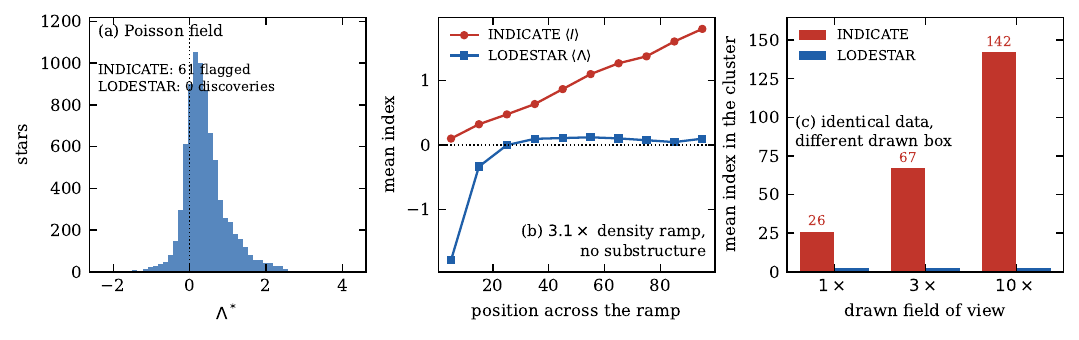}
\caption{Three behaviours that distinguish a local from a global reference, on
  synthetic fields. \textbf{(a)} A Poisson field of 8000 points: $\Lam^*$ is
  centred on zero and BH-FDR returns no discoveries, while a fixed $3\sigma$
  cut flags 61. \textbf{(b)} A smooth $3.1\times$ density ramp with no
  substructure: the globally referenced index tracks the ramp, the local
  contrast stays at zero. \textbf{(c)} Identical data in three differently
  drawn boxes: the global index scales with the drawn area; $\Lam$ does not.}
\label{fig:calib}
\end{figure*}

\paragraph{What a local reference changes.} Figure~\ref{fig:calib} shows the
difference on synthetic fields. On a smooth $3.1\times$ density ramp with no
substructure, the globally referenced index reports a mean of 1.66 on the
dense side against 0.33 on the sparse side and calls 7.2\% of stars
clustered; \lodestar\ detects none. Enlarging the drawn box to $3\times$ and
$10\times$ the data extent takes the global index inside one cluster from 25.8
to 67.0 to 142.1, while $\Lam$ is unchanged. The density independence shown by
\citet{buckner2019} holds on \emph{homogeneous} fields, where the whole field
is rescaled together, and does not transfer to a field with an internal
gradient. On a uniform field seeded with clusters the two statistics recover
members equally well. A global reference is the right one where the
background is smooth and well below the structures; $k_{\rm bg}$ moves
\lodestar\ towards it, while a global index has no setting that recovers a
local reference.

\paragraph{Held-out validation.} With the configuration frozen, we test on
\HoFieldsTwo\ 2D and \HoFieldsThree\ 3D fields from generator families not
used for any choice: Gaussian, Plummer and filamentary clusters of 20--640
members and central contrast 3--100, on uniform, ramped and patchy
backgrounds. \lodestar\ and \indicate\ are level in 2D ($F_1$ of \HoLodTwo\%
and \HoIndTwo\%); in 3D \lodestar\ has the highest $F_1$ of the methods
compared, \HoLodThree\% against \HoIndThree\% for \indicate\ and
\HoHdbTThree\% for a tuned HDBSCAN \citep{campello2013}. Competitors tuned on
the calibration fields did no better than at their defaults.

\section{Sco-Cen and Orion in three dimensions}
\label{sec:3d}

\paragraph{Samples.} For Sco-Cen we use the SigMA census
\citep{ratzenbock2023}: 13\,103 members with distance posteriors, median
distance 140~pc and median distance error $\sigd = 1.01$~pc. For Orion we use
the \citet{zari2018} pre-main-sequence census matched to \textit{Gaia} DR3
\citep{gaiadr3}, with $1.8 < \varpi < 4.0$~mas, $\mathrm{RUWE} < 1.4$ and
$\varpi/\sigma_\varpi > 20$: 5512 stars, median distance 361~pc and
$\sigd = 5.97$~pc. The two differ by a factor six in depth precision while
containing structures of a few pc, which is what makes the comparison
informative.

\begin{figure*}
\centering
\includegraphics[width=\textwidth]{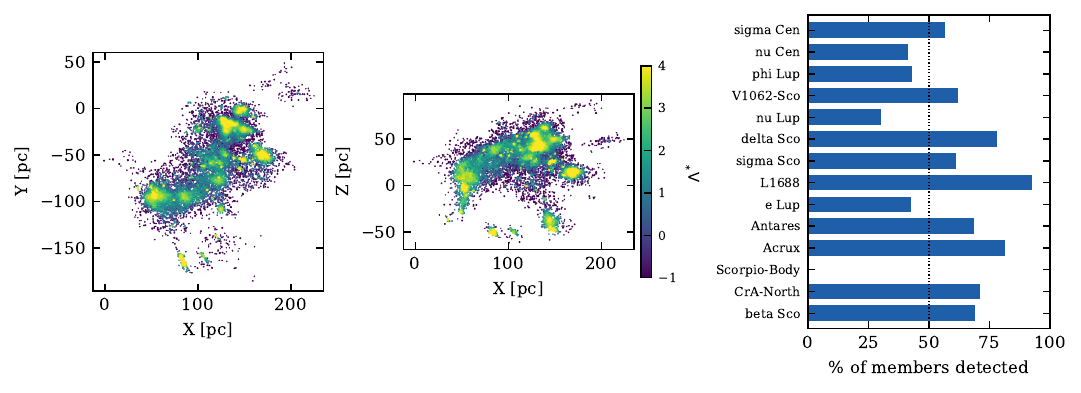}
\caption{Sco-Cen. \emph{Left, centre:} the sample in Galactic Cartesian
  coordinates, coloured by the contrast $\Lam^*$ at each star's most
  significant scale. \emph{Right:} fraction of members detected at
  $q = 0.01$, for the fourteen richest SigMA groups; the statistic was given
  positions only and no membership information. Scorpio-Body, with 373
  members, is the clearest case of a published group that is not a local
  overdensity.}
\label{fig:scocen}
\end{figure*}

\begin{figure*}
\centering
\includegraphics[width=\textwidth]{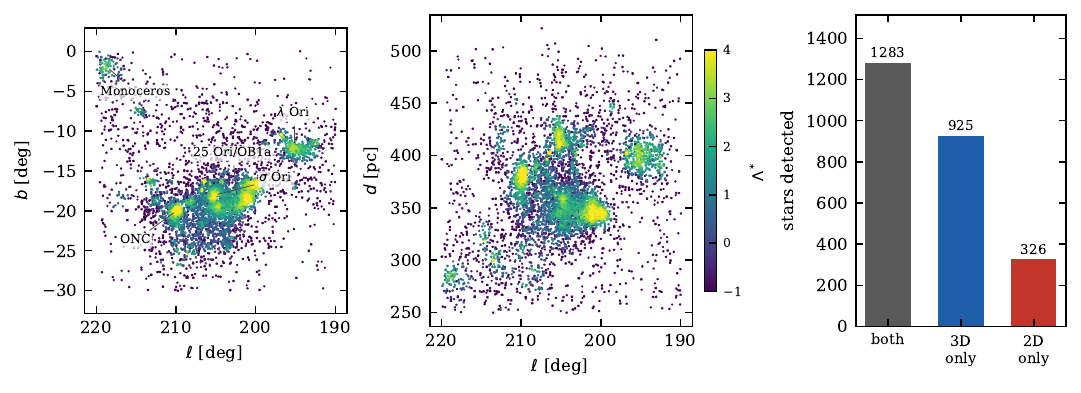}
\caption{Orion. \emph{Left:} sky distribution coloured by $\Lam^*$, with the
  associations recovered from positions alone. \emph{Centre:} the same stars in
  distance against Galactic longitude. \emph{Right:} detections in 3D against
  detections from the projected positions of the identical stars ---
  \OriOnlyThree{} stars are found only with depth, \OriOnlyTwo{} only without
  it.}
\label{fig:orion}
\end{figure*}

\paragraph{Recovery and what depth adds.} Given positions only, \ScoDet\% of
Sco-Cen stars are significant local overdensities, and \ScoGroupsOver{} of the
\ScoNGroups{} SigMA groups have more than half their members detected; the
exception is Scorpio-Body, a kinematic selection with \ScoRateScorpioBody\% of
its 373 members detected, which is not a local overdensity at any scale
tested (Fig.~\ref{fig:scocen}). In Orion \OriDet\% of stars are detected, and
the ONC, 25~Ori/OB1a, $\sigma$~Ori, $\lambda$~Ori and a small Monoceros group
are recovered without being named (Fig.~\ref{fig:orion}). Re-running the identical stars on their tangent-plane
projection, depth adds \ScoOnlyThree{} detections in Sco-Cen (and removes
\ScoOnlyTwo) and \OriOnlyThree{} in Orion (removing \OriOnlyTwo), for every
$k_{\rm bg}$ tested.

\paragraph{Is the depth real?} We first asked whether neighbourhoods are more
aligned with the line of sight than when the distances are permuted. Neither
region shows a significant excess (Sco-Cen $\ScoLosEx$ [$\ScoLosLo$,
$\ScoLosHi$], Orion $\OriLosEx$ [$\OriLosLo$, $\OriLosHi$], from a sky-block
bootstrap), and mocks of known truth show that the diagnostic responds to
groups superposed along the same sightlines rather than to parallax smearing,
so we do not use it as evidence. We answer the question instead with the
depths of the groups.

\begin{figure*}
\centering
\includegraphics[width=\textwidth]{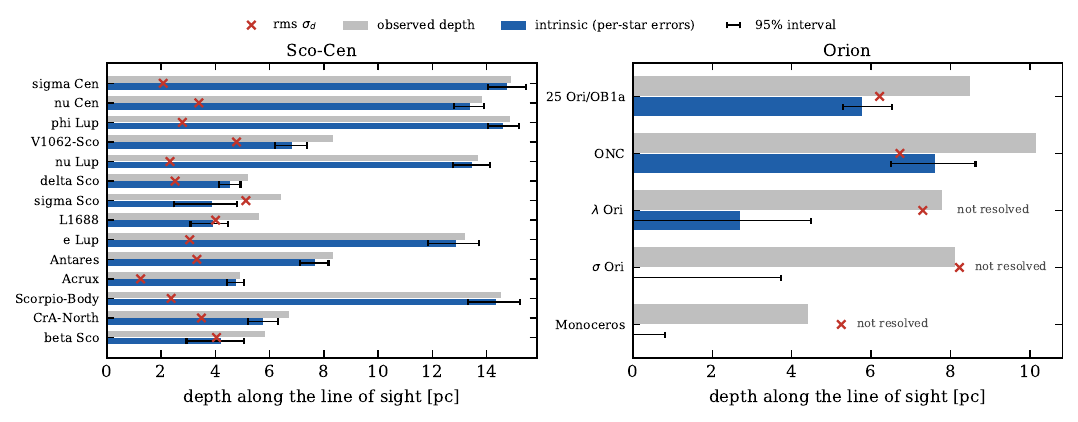}
\caption{Observed line-of-sight depth of each group at DR3 (grey), the
  intrinsic depth after removing each member's distance error in quadrature
  (blue) with its 95\% interval over a member bootstrap and parallax
  systematics, and the members' rms $\sigd$ (red cross). Groups whose
  intrinsic variance is not positive at 97.5\% are marked ``not resolved''.}
\label{fig:depths}
\end{figure*}

\paragraph{Intrinsic group depths.}
\label{sec:depths}
For each group we measure the dispersion along its mean line of sight and
remove the mean of the members' $\sigd^2$. The uncertainty combines a
bootstrap over members with a Monte Carlo over parallax systematics: a global
zero-point offset of \SysGlobal~$\mu$as, a magnitude term of
$\pm\SysMag~\mu$as \citep{lindegren2021}, and a spatially correlated field of
rms \SysField~$\mu$as \citep{maizapellaniz2021}. A group is \emph{resolved}
if its intrinsic variance is positive with probability above 97.5\%
(Fig.~\ref{fig:depths}). In Sco-Cen \ScoGroupsRes{} of the \ScoGroupsDepth{}
groups with at least 25 members are resolved; $\sigma$~Cen has an intrinsic
depth of \ScoSigmaCenInt\ pc. At 140~pc the systematics move a depth by a few
tenths of a parsec: these depths are measurements. In Orion only
\OriGroupsRes{} of \OriNGroups{} groups are resolved: the ONC at \OriONCInt\
pc [\OriONCLo, \OriONCHi] under an rms $\sigd$ of \OriONCSd~pc, and
25~Ori/OB1a at \OriTwentyFiveInt\ pc; $\sigma$~Ori and Monoceros are
consistent with zero depth and $\lambda$~Ori is not resolved. There is no
correlation between contrast and distance in either region, and the border
correction leaves these results unchanged.

\section{Carina in projection}
\label{sec:carina}

\begin{figure}
\centering
\includegraphics[width=\columnwidth]{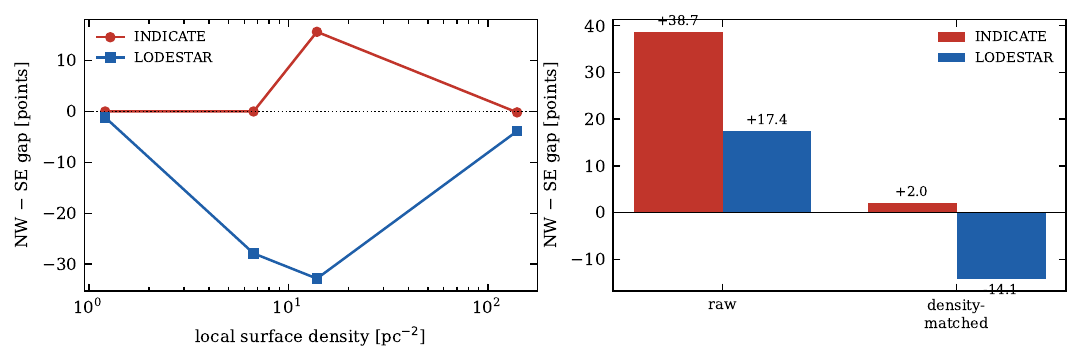}
\caption{The Carina NW/SE comparison. \emph{Left:} the NW$-$SE gap in the
  fraction of stars called clustered, within bins of local surface density.
  \emph{Right:} the gap raw and after density matching (95\% intervals from a
  block bootstrap).}
\label{fig:carina}
\end{figure}

At 2.35~kpc \citep{goppl2022} Carina's parallaxes give $\sigd \approx 440$~pc
against structures of 1--5~pc, so the analysis is in projection. It is
included because a projected, globally referenced index has been used there
to draw a physical conclusion. \citet{buckner2019} report that NW and SE stars
have ``significantly different clustering tendencies'', 49.9\% of NW stars
above threshold against 9.1\% in the SE. We reproduce their Table~2 on their
catalogue \citep[][2790 stars]{kuhn2014} to within one or two stars once the
undocumented drawn area is solved for.

The NW is $2.5\times$ denser than the SE in median local surface density, so
we test the null hypothesis that, \emph{at fixed local surface density}, the
probability of being called clustered does not depend on the region.
Intervals come from resampling \CarBlockPc$\times$\CarBlockPc~pc blocks of the
field, since stars in one cluster are not independent. Within equal-count
density bins the globally referenced gap of $\CmpIndCarRaw$ points becomes
$\CmpIndCarMatched$ [$\CarIndMatchedLo$, $\CarIndMatchedHi$]; a logistic
regression on the density and the region gives $\CarIndAME$ [$\CarIndAMELo$,
$\CarIndAMEHi$] (Fig.~\ref{fig:carina}). Every other method we ran gives the
same answer: none finds a matched difference above $\CmpMaxMatched$ points.
The two regions therefore differ primarily in surface density, and the
inference from the raw difference to differences in star-formation activity
is not supported. Two related conclusions of \citet{buckner2019} are tested
too. Of the sub-clusters they flagged as possible field fluctuations, R and F
are confirmed, but P (151 stars) is a significant local overdensity at every
scale tested. And the excess of concentrations around massive stars is robust:
OB \CarOB\% against non-OB \CarNonOB\%, odds ratio \CarOdds, Fisher
$p = \CarFisherP$, separately in the NW and in the SE.

\section{\textit{Gaia} DR4: the three-dimensional analysis repeated}
\label{sec:dr4}

DR4 rests on 66 months of data against DR3's 34. ESA's performance model
\citep{esaperf} predicts parallax errors smaller by \DRModelPlxGain\ and
proper-motion errors by \DRModelPmGain. We repeat Sect.~\ref{sec:3d} with the
configuration, selections, group memberships and seeds unchanged.

\paragraph{Samples.}
\label{sec:dr4samples}
DR4 sources are linked to the census identifiers through the cross-release
neighbourhood table distributed with DR4, with no positional crossmatch. We
keep stars with $\mathrm{RUWE} < 1.4$, $\varpi/\sigma_\varpi > 10$ (Sco-Cen)
or the Orion selection, and no \texttt{unreliable\_astrometry} flag. Stars
whose distance moved by more than $5\sigma$ between releases
(\DRScoMovedPct\% in Sco-Cen, \DROriMoved\ in Orion) are genuine revisions,
plausibly unresolved binaries; a handful of them changes a group's depth by
tens of parsecs, so they are excluded from \emph{both} releases. Every
comparison below is on identical stars: \DRScoN{} in Sco-Cen and \DROriN{} in
Orion.

\begin{table*}
\caption{The three-dimensional analysis at DR3 and DR4, on identical stars.}
\label{tab:dr4}
\centering
\begin{tabular}{lrrrr}
\hline\hline
 & \multicolumn{2}{c}{Sco-Cen} & \multicolumn{2}{c}{Orion} \\
 & DR3 & DR4 & DR3 & DR4 \\
\hline
stars                                    & \DRScoN & \DRScoN & \DROriN & \DROriN \\
median $\sigd$ (pc)                      & \DRScoSdThree & \DRScoSdFour & \DROriSdThree & \DROriSdFour \\
detected in 3D                           & \DRScoDetThree & \DRScoDetFour & \DROriDetThree & \DROriDetFour \\
detections with stability $< 0.5$        & \DRScoUnstableThree & \DRScoUnstableFour & \DROriUnstableThree & \DROriUnstableFour \\
median 68\% width of $\Lam^*$            & \DRScoLamCIThree & \DRScoLamCIFour & \DROriLamCIThree & \DROriLamCIFour \\
LOS alignment excess                     & $\DRScoLosExThree$ & $\DRScoLosExFour$ & $\DROriLosExThree$ & $\DROriLosExFour$ \\
groups resolved in depth                 & \DRScoResThree/\DRScoNGroups & \DRScoResFour/\DRScoNGroups & \DROriResThree/\DROriNGroups & \DROriResFour/\DROriNGroups \\
\hline
\end{tabular}
\end{table*}

\begin{figure*}
\centering
\includegraphics[width=\textwidth]{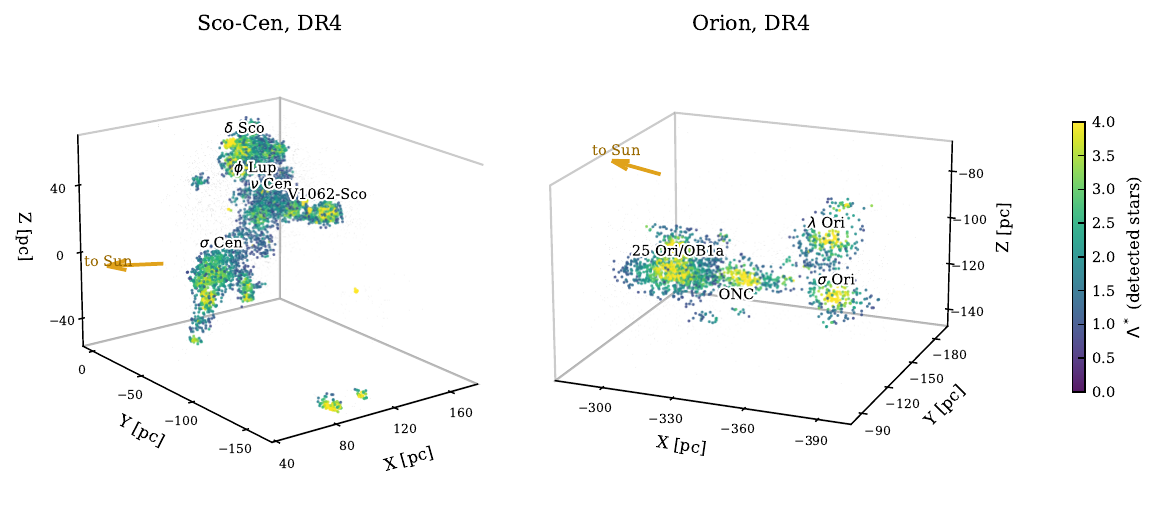}
\caption{Sco-Cen (\emph{left}) and Orion (\emph{right}) at DR4 in three
  dimensions, in heliocentric Galactic coordinates, seen across the mean line
  of sight; the arrow points towards the Sun. Stars detected at $q = 0.01$ are
  coloured by $\Lam^*$, the rest of the \DRScoN{} and \DROriN{} common stars
  are a faint grey haze. The Orion box holds the four central groups;
  Monoceros and a few isolated detections fall outside it, as do a few
  isolated detections in Sco-Cen. In Orion each group's extent towards the Sun is
  partly the distance error (median $\sigd$ \DROriSdFour~pc).}
\label{fig:cube}
\end{figure*}

\paragraph{Precision.} On identical stars the Orion parallax error falls by
\DROriPlxGain\ and the proper-motion error by \DROriPmGain, against the
forecast \DRModelPlxGain\ and \DRModelPmGain; Orion uses catalogue errors in
both releases and is the clean test of the model. In Sco-Cen the factor is
\DRScoPlxGain, with the DR3 error taken from the SigMA distance posteriors.
The median $\sigd$ falls from \DRScoSdThree\ to \DRScoSdFour\ pc in Sco-Cen and
from \DROriSdThree\ to \DROriSdFour\ pc in Orion (Table~\ref{tab:dr4});
Fig.~\ref{fig:cube} shows both regions at DR4.

\paragraph{Sco-Cen.} Detection was settled at DR3: \DRScoAgree\% of stars get
the same verdict. DR4 changes the confidence attached to each detection ---
unstable detections fall from \DRScoUnstableThree{} to \DRScoUnstableFour{}
and the credible intervals of $\Lam^*$ narrow by a quarter --- and the group
depths: \DRScoResFour{} of \DRScoNGroups{} groups are now resolved against
\DRScoResThree, the new ones being \DRScoNewlyResolved, whose DR3 intervals
reached zero. No group resolved at DR3 is lost, and depths resolved in both
releases agree ($\sigma$~Cen \DRScoSigmaCenThree\ and \DRScoSigmaCenFour\ pc):
the DR3 depths stand. The line-of-sight excess does not move.

\paragraph{Core splitting.} At DR3, 2~pc single-linkage on the detections
splits \ScoNSplit{} SigMA groups into two or more cores of at least 15 stars,
although SigMA's mode-merging kept each as one group. With $\sigd$ now well
below the linking length we test the split. The null for a group is what
SigMA's merging accepted: a single smooth component with the group's own mean
and error-deconvolved covariance, drawn as a Gaussian and as a uniform
ellipsoid. Each realization replaces the group in the otherwise unchanged
field, receives the members' own parallax errors and goes through the same
pipeline; the statistic is the size of the second core. With \CSMocks{}
realizations per group, null and release, a split counts if it is significant
under both nulls after Benjamini--Hochberg across the \CSTested{} groups that
split in either release. The splits of \CSBoth{} are reached by no null
realization in either release: their cores are separate structures that
SigMA merged. \CSNewFour{} becomes significant only at DR4, as a real split
should once the errors fall, and no split significant at DR3 loses
significance. The others --- \CSNotSig{} --- are not significant; for
$\delta$~Sco, $\sigma$~Sco and Acrux a single smooth group splits in
\CSSmoothLo--\CSSmoothHi\% of realizations, and SigMA's merging stands.

\paragraph{Orion.} Detection behaves as in Sco-Cen (\DROriAgree\% agreement,
unstable detections from \DROriUnstableThree{} to \DROriUnstableFour). The
group depths change more. \DROriResFour{} of \DROriNGroups{} groups are
resolved at DR4 against \DROriResThree, including the two set up in advance as
the test: $\lambda$~Ori at \DROriLambdaIntFour\ pc and $\sigma$~Ori at
\DROriSigmaIntFour\ pc, against \DROriLambdaIntThree\ pc and an upper limit of
\DROriSigmaHiThree\ pc at DR3. But the two groups resolved in both releases
do not agree as Sco-Cen's do: the ONC is at \DROriONCIntThree\ pc at DR3
(95\%: \DROriONCLoThree--\DROriONCHiThree) and \DROriONCIntFour\ pc at DR4,
and 25~Ori/OB1a at \DROriTwentyFiveIntThree\ and \DROriTwentyFiveIntFour\ pc,
the DR4 values above the DR3 intervals. This is not an artefact of the
deconvolution: the observed spread of the ONC rises from \DROriONCObsThree\ to
\DROriONCObsFour\ pc while the error it is corrected for falls from
\DROriONCSdRmsThree\ to \DROriONCSdRmsFour\ pc. With correct errors in both
releases the observed spread would have fallen. Either the DR3 errors were too
large in this field or the DR4 errors are too small; the releases share their
early epochs, so comparing them cannot decide. Across the whole sample the
DR4$-$DR3 parallax differences scatter by less than the combined errors,
which argues against a general underestimate in DR4. DR4 parallaxes are
smaller than DR3's by a median \DROriDplx~$\mu$as, close to DR4's published
\texttt{tentative\_parallax\_bias} (\DROriBiasMed~$\mu$as) less the DR3
zero-point; subtracting it shifts the distance scale but leaves the ONC at
\DROriONCIntZp\ pc. What holds in both releases is the ordering --- the ONC
and 25~Ori/OB1a are the deepest groups --- while the absolute depths need an
independent calibration of the parallax errors, such as VLBI parallaxes in
the ONC.

\paragraph{Carina.} Depth remains out of reach ($\sigd \approx 330$~pc at
$G = 17$); the DR4 gain there is kinematic, with tangential velocities of
0.36~km~s$^{-1}$, which allows the NW/SE comparison to be repeated in
velocity space. That analysis is left to a separate paper.

\section{Conclusions}
\label{sec:conclusions}

\begin{enumerate}
\item \lodestar\ tests whether an object is significantly denser, at some
      scale $k \le 32$, than its own $k_{\rm bg}$ nearest neighbours. The local
      reference removes the dependence on the drawn area and on large-scale
      gradients. The procedure is calibrated to within a factor
      \NcTailLo--\NcTailHi\ down to $10^{-4}$; given the survey window, a
      border correction restores the nominal false-discovery rate in bounded
      3D samples.
\item On held-out fields it matches \indicate\ in 2D and has the highest $F_1$
      of the methods compared in 3D.
\item In 3D it recovers the Sco-Cen groups and the Orion associations from
      positions alone, and depth adds \ScoOnlyThree{} and \OriOnlyThree{}
      detections. At DR3 \ScoGroupsRes{} of \ScoGroupsDepth{} Sco-Cen groups
      are resolved in depth, against \OriGroupsRes{} of \OriNGroups{} in
      Orion.
\item At DR4, on identical stars, \DRScoResFour{} of \DRScoNGroups{} Sco-Cen
      groups are resolved, no DR3 depth is revised beyond its interval, and
      unstable detections halve. The core splits of \CSBoth{} are real in
      both releases and that of \CSNewFour{} at DR4; the other split groups
      are consistent with SigMA's merging.
\item In Orion \DROriResFour{} of \DROriNGroups{} groups are resolved at DR4,
      including $\lambda$~Ori and $\sigma$~Ori, but the ONC and 25~Ori/OB1a
      come out deeper than their DR3 intervals allow, so the parallax errors
      in that field are miscalibrated in one of the releases.
\item DR4 parallax errors are smaller than DR3's by \DROriPlxGain\ in Orion,
      against \DRModelPlxGain\ forecast; \DRScoMovedPct\% of Sco-Cen members
      move by more than $5\sigma$ between releases and must be excluded from
      any release-to-release comparison.
\item In Carina, a published NW/SE difference of $\CmpIndCarRaw$ points is
      $\CarIndAME$ [$\CarIndAMELo$, $\CarIndAMEHi$] at matched local surface
      density: the regions differ primarily in density.
\end{enumerate}

\section*{Data availability}
The code, configurations, seeds, synthetic-data generators and the scripts
that produce every number, table and figure from the public catalogues are at
\url{https://github.com/jesusjuansalgado/lodestar} (version~0.4.0), together
with the extended version of this paper (\texttt{paper/lodestar-extended.tex}).
The numbers in the text are written by \texttt{scripts/paper\_numbers.py},
which also checks the claims the text makes against them. The input catalogues
are those of \citet{ratzenbock2023}, \citet{zari2018} matched to \textit{Gaia}
DR3 and DR4, and \citet{kuhn2014}. DR4 was retrieved from the TAP service of
the Astronomisches Rechen-Institut, Heidelberg, and the DR3 astrometry of the
Orion sample from the GAVO Data Center (\texttt{gaia.dr3lite}).

\section*{Acknowledgements}
This work made use of data from the European Space Agency mission {\it Gaia},
processed by the {\it Gaia} Data Processing and Analysis Consortium (DPAC).

\emph{Use of generative AI.} The code and the draft of this paper were
developed with the help of Claude Code, an AI programming assistant by
Anthropic based on the Claude large language models, used under the author's
direction. It wrote and ran analysis code, including the retrieval of
\textit{Gaia} DR4, the DR3--DR4 comparison and the core-splitting test,
produced the figures, and drafted and edited the text. The author reviewed
the code, the results and the text, and takes full responsibility for the
content of this paper. The analysis was further validated in the following
ways. Every number in the paper is written by a script from the result files
of the pipeline, and \NClaims\ statements the text makes are checked
automatically against those files whenever the manuscript is rebuilt. The
statistic and the comparison methods are tested on simulated fields with
known truth, including held-out fields that played no part in choosing any
setting (Sect.~\ref{sec:calib}), and the code has a unit-test suite. The DR3
analysis was reproduced before it was repeated on DR4. The code,
configurations and random seeds are public, so every result can be
regenerated independently.

\bibliographystyle{aasjournal}
\bibliography{refs}

\end{document}